\documentclass[%
amsmath,amssymb,
aps, physrev,
]{revtex4-2}

\usepackage{xcolor}

\usepackage[T1]{fontenc}
\usepackage{array}
\usepackage{multirow}
\usepackage{amsmath}
\usepackage{slashed}
\usepackage{IEEEtrantools}
\usepackage{amstext,amssymb}
\usepackage{graphicx}
\usepackage{graphicx,wrapfig}
\usepackage{orcidlink}
\usepackage{comment}
\usepackage{hyperref}
\hypersetup{
    colorlinks=true,
    citecolor=red,
    linkcolor=black,
    urlcolor=blue
}
\definecolor{mymaroon}{RGB}{120,45,45}

\begin{document}
\title{\textcolor{mymaroon}{Investigating Leptogenesis in a Modular $A_4$ Type-III Seesaw framework with Fast Cosmic Expansion}}


\author{Debjyoti Dutta}
\email{debjyotiduttaslg@gmail.com}

\author{Priya}
\email{kashyappriya963@gmail.com}

\author{B. C. Chauhan}
\email{bcawak@hpcu.ac.in}
\affiliation{Department of Physics and Astronomical Science, Central University of Himachal Pradesh, Dharamshala (HP) 176215, India}

\begin{abstract}
\vspace{0.8cm} 

\noindent In this work, we investigate a non-holomorphic modular $A_4$ extension of the Standard Model(SM) based on the Type-III seesaw mechanism, and study its implications for neutrino masses and leptogenesis. The non-holomorphic modular symmetry constrains the flavor structure of the Yukawa sector, while the additional scalar field modifies the expansion history of the early Universe, leading to a fast-expanding cosmological background during the leptogenesis epoch. The resulting neutrino mass matrices are tested with current neutrino oscillation data through a $\chi^2$ analysis employing the experimentally allowed ranges of the neutrino mixing parameters and mass-squared differences. We further examine the generation of the baryon asymmetry via thermal leptogenesis arising from the CP-violating, out-of-equilibrium decays of the lightest fermion triplet. The mass spectrum of the fermion triplets is found to be consistent with the Davidson-Ibarra bound, allowing for a CP asymmetry sufficient to reproduce the observed baryon-to-photon ratio. We show that the enhanced Hubble expansion rate induced by the scalar field can significantly modify the washout dynamics and the resulting lepton asymmetry compared to the standard radiation-dominated scenario. Our results demonstrate the interplay between non-holomorphic modular flavor symmetry, non-standard cosmological expansion, neutrino mass generation, and the origin of the cosmic matter-antimatter asymmetry.

\end{abstract}

\maketitle

\section{Introduction}
\noindent
The discovery of neutrino oscillations has firmly established that neutrinos possess tiny but non-zero masses, providing compelling evidence for physics beyond the Standard Model (SM). At the same time, understanding the origin of the observed pattern of fermion masses and flavor mixing remains one of the central open problems in particle physics. A successful extension of the SM should therefore not only explain the origin of neutrino masses but also provide a predictive framework for the flavor structure of the fermion sector. In this context, discrete flavor symmetries have emerged as a well-motivated approach to understanding neutrino masses and lepton mixing patterns~\cite{Grossman:1998jj, Barman:2025bru, Chauhan:2023faf, Priya:2025khf, Priya:2026ytf, Tapender:2023kdk, Tapender:2025cfc,CarcamoHernandez:2026pis,deMedeirosVarzielas:2025byb,deMedeirosVarzielas:2026lfw,Ishiguro:2022pde}. Among the various proposals, modular symmetry has attracted considerable attention as an economical and predictive framework. Unlike conventional discrete flavor symmetry models, which typically require several flavon fields and a large number of free parameters, modular-invariant theories identify the Yukawa couplings with modular forms of the modulus field. Consequently, the flavor structure is highly constrained, leading to a significant reduction in the number of free parameters while enhancing the predictive power of the model.

The modular flavor models have been formulated within the framework of low-energy supersymmetry (SUSY), where modular invariance naturally arises and the Yukawa couplings are described by holomorphic modular forms. Over the past few years, modular flavor symmetry has been extensively explored in the literature~\cite{Feruglio:2017spp, Ohki:2020bpo, deAdelhartToorop:2011re, Feruglio:2021dte, Kashav:2024lkr, Singh:2024imk, Kashav:2021zir, Kumar:2023moh,Mishra:2023ekx,Kobayashi:2021pav,Ishiguro:2022pde}. However, despite extensive experimental searches, no evidence for low-energy SUSY has been observed so far. This has motivated the exploration of alternative realizations of modular symmetry that do not rely on SUSY while preserving its predictive character.

A significant advance in this direction was made by Qu and Ding, who proposed a non-holomorphic modular framework in which the Yukawa couplings are described by polyharmonic Maaß forms instead of conventional holomorphic modular forms~\cite{Qu:2024rns}. This formulation extends modular flavor symmetry beyond supersymmetric theories without sacrificing its predictive nature. Since its introduction, non-holomorphic modular symmetry has been applied to a wide range of topics, including neutrino masses, lepton flavor mixing, CP violation, leptogenesis, and other aspects of particle phenomenology~\cite{Dey:2025zld,Kumar:2024uxn,Kumar:2025nut,Ding:2024inn,Nomura:2024vzw,Li:2024svh,Loualidi:2025tgw,Li:2025kcr,Nomura:2024nwh,Okada:2025jjo,Abbas:2025nlv,Gao:2025jlw,Jangid:2025thp,Nomura:2025ovm,Nomura:2025raf,Zhang:2025dsa,Nasri:2026nbf,Tapender:2026ets,Zhang:2026kyy,Majhi:2026jdk,Loualidi:2026pld,Abbas:2026siw,Nanda:2025lem,Cheshta:2026fls,Nomura:2024atp,Priya:2025wdm,Ding:2019gof,Okada:2020ukr,Kashav:2024lkr,Dutta:2026dzh,Tavartkiladze:2025oiq,Nomura:2024ghc,Ding:2024xhz,Kobayashi:2021ajl,Priya:2026ehe,Chakra:2026jdp}. These studies demonstrate that the non-holomorphic framework provides a promising and versatile approach to constructing realistic flavor models without invoking low-energy SUSY.

Among the proposed mechanisms for generating tiny neutrino masses, the seesaw mechanism remains one of the most compelling and theoretically well-motivated scenarios. In particular, the Type-III seesaw mechanism extends the Standard Model by introducing heavy fermionic $SU(2)_L$ triplets with zero hypercharge~\cite{Foot:1988aq}. Following electroweak symmetry breaking, the Yukawa interactions of these triplets with the Standard Model lepton and Higgs doublets generate light Majorana neutrino masses through the seesaw mechanism. In addition to explaining neutrino masses, the heavy fermion triplets provide new sources of lepton-number and CP violation, making the Type-III seesaw framework an attractive setting for thermal leptogenesis and for explaining the observed baryon asymmetry of the Universe(BAU).

The conventional picture of thermal leptogenesis assumes that the early Universe is radiation dominated. However, several well-motivated extensions of the Standard Model predict a non-standard cosmological history before the onset of Big Bang nucleosynthesis, during which the expansion rate of the Universe can differ significantly from that of the standard radiation-dominated scenario. Such a fast-expanding phase modifies the thermal evolution of heavy particles, changes the efficiency of washout processes, and can therefore have a significant impact on the generation of the baryon asymmetry. Studying leptogenesis in a non-standard cosmological background thus provides an opportunity to reassess the viable parameter space of neutrino mass models.

In this work, we study a non-holomorphic modular flavor model based on the Type-III seesaw mechanism.  Within this framework, the heavy fermion triplets generate light neutrino masses through the seesaw mechanism, while the CP-violating out-of-equilibrium decay of the lightest fermion triplet produces the lepton asymmetry required for successful thermal leptogenesis. The additional scalar field modifies the expansion history before the onset of the standard radiation-dominated era, thereby altering the interplay between the Hubble expansion rate and the interaction rates of the heavy fermion triplets. Non-standard cosmological expansion in the context of leptogenesis with heavy right-handed neutrinos has been studied in the literature~\cite{Chen:2019etb}. The implications of a fast-expanding Universe for leptogenesis in the fermion-triplet framework have also been investigated~\cite{Arora:2026ckn}. In the present work, we extend these studies by incorporating modular symmetry into the Type-III seesaw framework. Unlike conventional approaches, where the Yukawa couplings are treated as independent free parameters, modular symmetry relates them to the complex modulus \(\tau\), thereby providing a more constrained and structured description of the flavor sector. An important feature of our framework is that we do not introduce any arbitrary CP-violating phases in the Yukawa couplings. Instead, CP violation originates from the complex nature of the modulus \(\tau\), which provides the source of CP violation required for successful leptogenesis. Thus, our framework connects the origin of CP violation and the generation of the baryon asymmetry with the underlying modular flavor structure, while also allowing us to investigate the effects of a non-standard expansion history of the early Universe.

The present framework differs from our earlier realization of non-holomorphic modular symmetry in the Type-III seesaw scenario \cite{Priya:2025wdm} through its field assignments. We adopt a different set of \(A_4\) representations and modular weights, leading to a modified structure of the Yukawa interactions and fermion mass matrices. We first investigate the resulting neutrino phenomenology and identify the parameter space compatible with the current neutrino oscillation data. The corresponding Yukawa couplings and heavy fermion mass parameters are then used to study thermal leptogenesis, ensuring that the generation of the baryon asymmetry is examined within the parameter space allowed by neutrino phenomenology. Furthermore, the scalar field also provides the additional energy density responsible for modifying the expansion history of the early Universe. This allows us to investigate the impact of fast expansion, considering \(n=1\) and \(n=2\), on the evolution of the fermion-triplet abundance, washout processes and the final baryon asymmetry.

\section{Model and Formalism}
\noindent In this work, we consider an extension of the SM by introducing a hyperchargeless $\mathrm{SU}(2)$ fermion triplet, as motivated by the type-III seesaw mechanism. Under the modular symmetry group $A_4$, the fermion triplet is assigned to the triplet representation with modular weight $-2$. The lepton doublets(L) transform as an $A_4$ triplet with modular weights $-2$, while the right-handed charged leptons($e_R, \, \mu_R, \, \tau_R$) are assigned to the singlet representations $1$, $1''$, and $1'$, with modular weight $0,\, 4,\, 4$, respectively. The Higgs field transforms as a singlet under $A_4$ with zero modular weight. The modular weight assignments of the fields are chosen in such a way that they ensure modular invariance of the Yukawa terms and generate the required structure of the lepton, Dirac and Majorana mass matrices. The complete field content, along with their corresponding modular weights and representation assignments, is summarized in Table~\ref{tab:field_content}. The invariant Yukawa Lagrangian is given as 
\vspace{-0.55cm}

\begin{equation}
\begin{split}
    -\mathcal{L} =\; & \alpha\, \bar{L}\, H\, e_R\, Y_3^{(-2)} + \beta\, \bar{L}\,  H\, \mu_R\, Y_3^{(2)} 
    + \gamma\,\bar{L}\, H\,  \tau_R\, Y_3^{(2)} \\[5pt]
    &  + g_1\, ( \bar{L}\,\Sigma_i )\, H\,  Y_1^{(-4)} + g_2\, ( \bar{L}\,\Sigma_i )_{\text{sym}}\, H\,  Y_3^{(-4)} 
    + g_2'\, (\bar{L}\, \Sigma_i )_{\text{asym}}  \, H\,  Y_3^{(-4)}\\[5pt]
    & + M_0\, Tr
    [\Sigma_i\, \Sigma_i]\, Y_1^{(-4)} \, +  M_1\, Tr
    [\Sigma_i\, \Sigma_i]\, Y_3^{(-4)} \, + \text{H.C.}
    \label{eq:Lagrangian}
\end{split}
\end{equation}

\begin{table}[t]
\centering
\begin{tabular}{|c| c| c| c |c|}
\hline 
 & $L$ & $e_R,\ \mu_R,\ \tau_R$ & $\Sigma_i$ & $H$  \\
\hline
$A_4$ & 3 & 1,\, 1'',\, 1' & 3 & 1  \\
$k_I$ & -2 & 0,\,4,\,4 & -2 & 0 \\
\hline
\end{tabular}
\caption{Field content and transformation properties under $A_4$, modular symmetry.}
\label{tab:field_content}
\end{table}

\noindent The corresponding charged lepton mass matrix is given as 
\begin{equation}
    M_L =  
    \begin{pmatrix}
        \alpha Y_{31}^{(-2)} &\alpha Y_{33}^{(-2)} & \alpha  Y_{32}^{(-2)} \\
        \beta Y_{32}^{(2)} & \beta Y_{31}^{(2)} & \beta Y_{33}^{(2)} \\
        \gamma Y_{33}^{(2)} & \gamma Y_{32}^{(2)} &\gamma Y_{31}^{(2)}
    \end{pmatrix}\frac{v_H}{\sqrt{2}},
\end{equation}

\noindent here $v_H$ is the $vev$ of the Higgs field. The charged lepton mass matrix $ M_L$ contains three real parameters $ \alpha, \beta$ and $\gamma $, which can be suitably chosen to reproduce the observed charged lepton masses. The diagonalization of $M_L$ is given as $U_L^\dagger M_L^\dagger M_L U_L = \text{Diag}{(|m_e|^2, |m_\mu|^2, |m_\tau|^2)}$. The corresponding Dirac mass matrix is given as 
\begin{equation}\label{mdyukawa}
    M_D =  v_H \begin{pmatrix}
         2 \frac{g_1}{3} Y_{31}^{(-4)} &   (\frac{g_1'}{2}-\frac{g_1}{3}) Y_{33}^{(-4)}&  -(\frac{g_1'}{2}+\frac{g_1}{3}) Y_{32}^{(-4)} \\
         -(\frac{g_1'}{2}+\frac{g_1}{3})Y_{33}^{(-4)} & 2 \frac{g_1}{3} Y_{32}^{(-4)} & g_1 Y_1^{(-4)}+(\frac{g_1'}{2}-\frac{g_1}{3}) Y_{31}^{(-4)} \\
         (\frac{g_1'}{2}-\frac{g_1}{3})Y_{32}^{(-4)} &  (\frac{g_1'}{2}+\frac{g_1}{3}) Y_{31}^{(-4)} & 2 \frac{g_1}{3} Y_{33}^{(-4)}
    \end{pmatrix}.
\end{equation}

\noindent The heavy fermion-triplet mass matrix is given as

\begin{equation}
    M_\Sigma =  \begin{pmatrix}
       M_0 Y_1^{(-4)}+ 2 M' Y_{31}^{(-4)} &   -M'Y_{33}^{(-4)}& - M' Y_{32}^{(-4)} \\
         - M' Y_{33}^{(-4)} & 2M' Y_{32}^{(-4)} &  M_0 Y_1^{(-4)}-M'Y_{31}^{(-4)} \\
         -M'Y_{32}^{(-4)} &  M_0 Y_1^{(-4)}-M'Y_{31}^{(-4)} & 2 M'Y_{33}^{(-4)}
    \end{pmatrix}.
\end{equation}
The mass matrix $M_\Sigma$, can be diagonalized by using the unitary matrix, such that, $U_R$ as $U_R^TM_\Sigma U_R = \text{diag}(M_{\Sigma 1},M_{\Sigma 2},M_{\Sigma 3})$.
\noindent Finally, the active neutrino mass matrix is obtained by the Type-III seesaw as follows
\begin{equation}
M_\nu = -M_D M_\Sigma^{-1} M_D^T.
\label{neutrinomassmatrix}
\end{equation}
The neutrino mass matrix given by Eqn. (\ref{neutrinomassmatrix}) is diagonalized using the relation $U_\nu^T M_\nu U_\nu = \text{diag}(m_{\nu_1}, m_{\nu_2}, m_{\nu_3})$. The mixing matrix $U_{\rm PMNS}$ = $U_L^\dagger U_\nu$, since the charged lepton mass matrix is not diagonal in the flavor basis.

\section{Neutrino Mass Matrix and Phenomenological Analysis}

\begin{figure}
    \centering
    \includegraphics[width=1.0\linewidth]{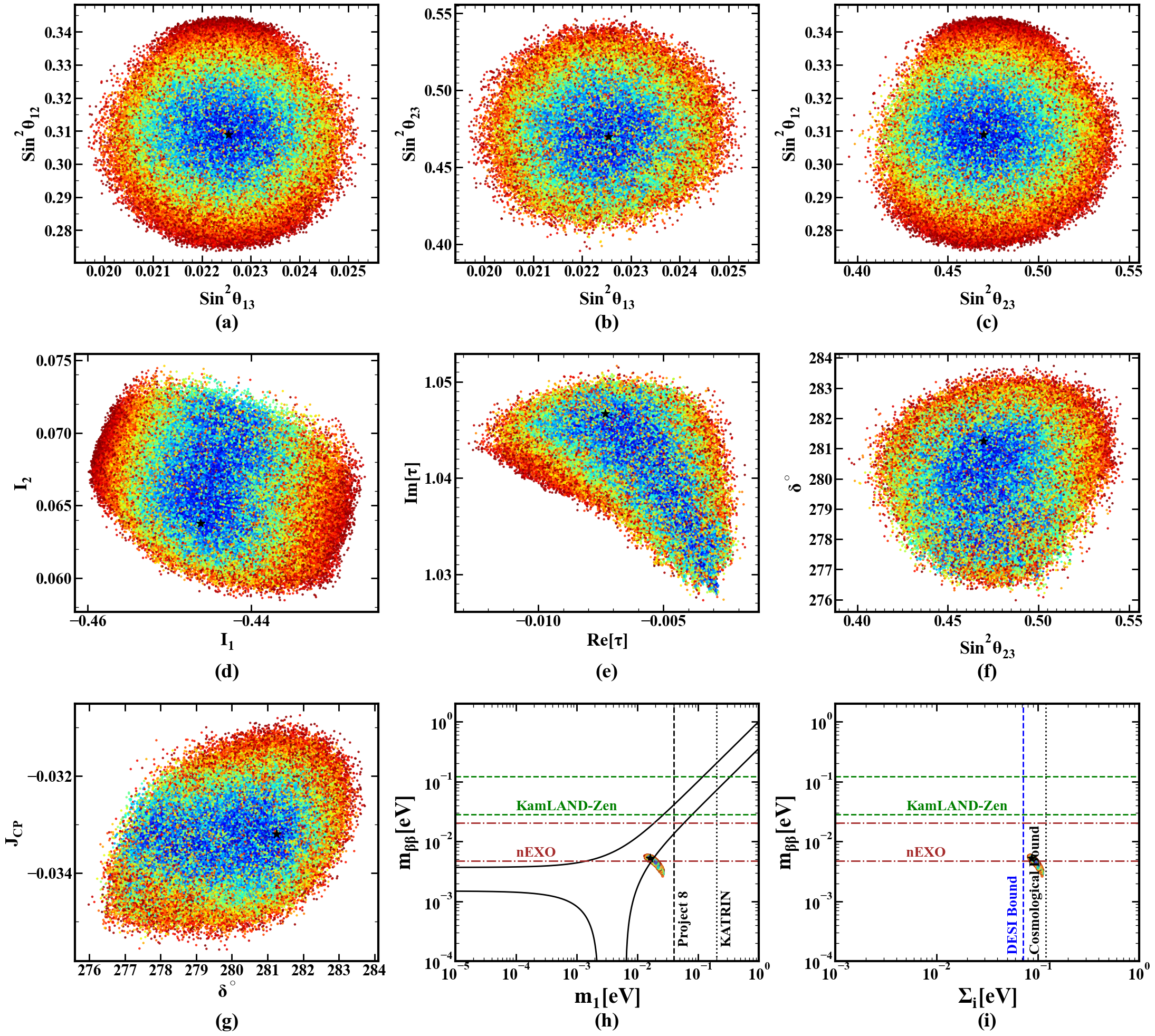}
    \includegraphics[width=0.5\linewidth]{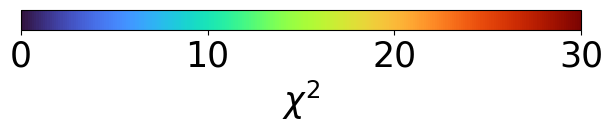}
    \caption{Correlations among the mixing angles, CP invarinats($I_1$ and $I_2$), real and imaginary part of complex modulas($\tau$), Dirac type CP phase($\delta^o$) and $\sin^2\theta_{23}$, Jarsklog invariant and $\delta^o$, effective Majorana mass($m_{\beta \beta}$) with lightest neutrino mass(m1) and $m_{\beta \beta}$ with sum of neutrino mass ($\Sigma_i$).The solid star indicates the best-fit value corresponding to $\chi^2_{\rm min} = 0.062$. The color bar shows $\chi^2$ values from 0 to 30.}
    \label{mixing_angle}
\end{figure}

\noindent In this work, we investigate the Type-III seesaw mechanism. To evaluate the viability of the proposed model, we perform a chi-square ($\chi^2$) analysis. The $\chi^2$ function employed in our study is defined as
\begin{equation}
\chi^2 = \sum_{i=1}^{7} \left( \frac{P_i - P_i^{0}}{\sigma_i} \right)^2,
\label{chisq}
\end{equation}
where $P_i$ denotes the model predicted value of the $i$-th observable, $P_i^{0}$ represents its corresponding best-fit value taken from NuFIT 6.1, and $\sigma_i$ is the associated $1\sigma$ uncertainty. In our analysis, we fit seven neutrino observables, namely the three leptonic mixing angles($\sin^2\theta_{12}, \sin^2\theta_{13}$ and $\sin^2\theta_{23}$), the two mass-squared differences($\Delta m_{21}^2$ and $\Delta m_{3l}^2$), and two charged lepton mass ratios($\frac{me}{m_\mu}$ and $\frac{m_\mu}{m_\tau}$). The free parameter are $\frac{\alpha}{\beta}$, $\frac{\gamma}{\beta}$, $g_1$, $g_2$, $g_2'$, $\frac{M_0}{M_1}$, $x$ and $y$. The Dirac CP-violating phase($\delta$) is not included as an input parameter due to its currently weak statistical significance. Fig.~\ref{mixing_angle}(a),(b) and (c) illustrate how well the model reproduces the experimental data for the leptonic mixing angles. All three mixing angles are found to be consistent with their respective experimental values within the $3\sigma$ ranges. In particular, the atmospheric mixing angle ($\sin^2\theta_{23}$) is predicted to lie in the first octant. These predictions can be tested at long baseline neutrino experiments, such as, DUNE~\cite{DUNE:2020fgq}, NO$\nu$A and hyper-kamiokande~\cite{Hyper-Kamiokande:2018ofw}. Fig.~\ref{mixing_angle}(d) shows the correlation between the CP invariants $I_1$ and $I_2$. The correlation between the real and imaginary parts of the complex modulus $\tau$ is presented in Fig.~\ref{mixing_angle}(e). The best-fit values are obtained as $\mathrm{Re}[\tau] = -0.007$ and $\mathrm{Im}[\tau] = 1.04$, corresponding to a minimum chi-square value of $\chi^2_{\min} = 0.062$. In Fig.~\ref{mixing_angle}(f), we display the correlation between the  $\delta$ and $\sin^2\theta_{23}$. The results indicate that $\delta$ is concentrated around a very narrow range $275^o - 284^o$, suggesting near-maximal CP violation. The correlation between the Jarlskog invariant $J_{\mathrm{CP}}$ and $\delta_{\mathrm{CP}}$ is shown in Fig.~\ref{mixing_angle}(g). The effective Majorana mass ($m_{\beta\beta}$) as a function of the lightest neutrino mass $m_1$ is depicted in Fig.~\ref{mixing_angle}(h). The predicted range of $m_{\beta\beta}$ is consistent with the current sensitivity of the nEXO experiment~\cite{nEXO:2021ujk}. The allowed range of $m_1$ is also compatible with the projected sensitivities of future neutrino mass measurements such as KATRIN~\cite{KATRIN:2022ayy} and Project 8~\cite{Project8:2022wqh}. Furthermore, the correlation between the effective Majorana mass and the sum of neutrino masses is found to be consistent with cosmological bound provided by the Planck data at 95\% confidence level(CL)~\cite{Planck:2018vyg}. Our results shows minor tension with the DESI experimental bound, but if we consider the loose bound of the DESI datasets, our results are still meaningful.

\begin{table}[]
    \centering
    \begin{tabular}{cccccccc}
    \hline \hline
         $\sin^2\theta_{12}$&  $\sin^2\theta_{23}$&  $\sin^2\theta_{13}$&  $\delta_{CP}^o$& $\Delta m_{solar}^2$ & $\Delta m_{atm}^2$ & $\Sigma_i [eV]$\\
         \hline
         0.309&   0.469&  0.022& 281.25 &  0.000076 & 0.00250 & 0.087 \\
         \hline \hline
    \end{tabular}
    \caption{Best fit values of neutrino observables corresponding to $\chi^2_{min} = 0.062$}
    \label{tab:neutrino_parameter}
\end{table}

\section{Leptogenesis}

\noindent
Within the Type-III seesaw framework, the observed BAU can be generated through thermal leptogenesis. In this scenario, the CP-violating and out-of-equilibrium decays of the heavy fermion triplets ($\Sigma_i$) generate a net lepton asymmetry, which is subsequently converted into a baryon asymmetry through electroweak sphaleron processes. Throughout this work, we assume a hierarchical mass spectrum, $M_{\Sigma_1}\ll M_{\Sigma_2}\ll M_{\Sigma_3}$, such that the lepton asymmetry generated by the heavier triplets is efficiently washed out before the decay of the lightest state. Consequently, the final baryon asymmetry is entirely determined by the dynamics of the lightest fermion triplet, $\Sigma_1$. The standard thermal leptogenesis is extensively studied in literature with fermion triplet~\cite{Priya:2026ehe,Priya:2025wdm, AristizabalSierra:2010mv,Mishra:2022egy,Vatsyayan:2022rth,Singh:2023eye,Mahapatra:2023dbr,Davidson:2002qv}

In modular-invariant theories, CP violation has a geometric origin and arises from the complex modulus $\tau$. At the modular fixed points, the value of $\tau$ uniquely determines the structure of the Yukawa couplings, thereby fixing the CP-violating interactions responsible for leptogenesis. In the present framework, the required CP asymmetry is generated through the out-of-equilibrium decays of the lightest fermion triplet. The corresponding CP asymmetry is given by

\begin{equation}
    \epsilon_i = -\sum_{j = 2,3} \frac{3}{2}\frac{M_{\Sigma_i}}{M_{\Sigma_j}} \frac{\Gamma_j}{M_{\Sigma_j}} I_j \frac{V_j - 2 S_j}{3},
\end{equation}

where

\begin{equation}
    I_j = \frac{\mathrm{Im}\left[(\tilde{Y}^\dagger \tilde{Y})_{ij}^2\right]}
    {(\tilde{Y}^\dagger \tilde{Y})_{ii}(\tilde{Y}^\dagger \tilde{Y})_{jj}}.
\end{equation}

\noindent Here, $\tilde{Y}=YU_LU_R$ with $Y=M_D/v$, while $V_j$ and $S_j$ denote the loop functions arising from the vertex and self-energy corrections, respectively

\begin{equation}
    V_j=\frac{M_{\Sigma_j}^2(M_{\Sigma_j}^2-M_{\Sigma_i}^2)}
    {(M_{\Sigma_j}^2-M_{\Sigma_i}^2)^2+M_{\Sigma_i}^2\Gamma_{\Sigma_j}^2},
\end{equation}

\begin{equation}
    S_j=
    2\frac{M_{\Sigma_j}^2}{M_{\Sigma_i}^2}
    \left[
    \left(
    1+\frac{M_{\Sigma_j}^2}{M_{\Sigma_i}^2}
    \right)
    \ln
    \left(
    1+\frac{M_{\Sigma_j}^2}{M_{\Sigma_i}^2}
    \right)
    -1
    \right].
\end{equation}

In the hierarchical limit, $M_{\Sigma_1}<M_{\Sigma_2}<M_{\Sigma_3}$, both loop functions approach unity~\cite{Hambye:2012fh,Albright:2003xb,Mishra:2022egy}. The decay width of the heavy fermion triplet is given by

\begin{equation}
\Gamma_{\Sigma_j}
=
\left(
\frac{(\tilde{Y}^\dagger\tilde{Y})_{jj}}
{8\pi}
\right)
M_{\Sigma_j}.
\end{equation}

\noindent The evolution of the heavy fermion abundance and the generated lepton asymmetry is governed by the coupled Boltzmann equations(BEs)

\begin{equation}
sHz\frac{dY_{\Sigma}}{dz}
=
-\gamma_D
\left(
\frac{Y_{\Sigma}}
{Y_{\Sigma}^{\rm eq}}
-1
\right)
-
2\gamma_A
\left(
\frac{Y_{\Sigma}^2}
{(Y_{\Sigma}^{\rm eq})^2}
-1
\right),
\label{ysigma}
\end{equation}

\begin{equation}
sHz\frac{dY_{B-L}}{dz}
=
-\gamma_D\epsilon_{\Sigma}
\left(
\frac{Y_{\Sigma}}
{Y_{\Sigma}^{\rm eq}}
-1
\right)
-
\frac{Y_{B-L}}
{Y_l^{\rm eq}}
\left(
\frac{\gamma_D}{2}
+\gamma_{\Sigma}^{\rm sub}
\right).
\end{equation}

Here, $Y_a=n_a/s$ denotes the yield of particle species $a$, where $n_a$ and $s$ represent its number density and the entropy density, respectively. The entropy density is given by $s=0.44\,g_*T^3$, while the dimensionless variable $z=M_{\Sigma_1}/T$ parametrizes the evolution of the thermal bath. The quantity $g_*$ denotes the effective number of relativistic degrees of freedom, and the Hubble expansion rate in the standard radiation-dominated Universe is

\[
H=1.66\,\frac{\sqrt{g_*}\,T^2}{M_{\rm Pl}}.
\]

The reaction density $\gamma$ characterizes the interaction rates entering the Boltzmann equations. The decay reaction density is given by

\begin{equation}
\gamma_D(z)
=
s(z)Y_{\Sigma}^{\rm eq}
\Gamma_{\Sigma}
\frac{K_1(z)}{K_2(z)},
\end{equation}

where $K_1(z)$ and $K_2(z)$ are the modified Bessel functions of the second kind. The gauge annihilation reaction density appearing in Eq.~(\ref{ysigma}) is

\begin{equation}
\gamma_A(z)
=
\frac{M_{\Sigma_1}T^3}{32\pi^3}
e^{-2z}
\left[
\frac{111g^4}{8\pi}
+\frac{3}{2z}
\left(
\frac{111g^4}{8\pi}
+\frac{51g^4}{16\pi}
\right)
+\mathcal{O}\left(\frac{1}{z^2}\right)
\right].
\end{equation}

Here, $g$ denotes the $SU(2)_L$ gauge coupling, while $\gamma_{\Sigma}^{\rm sub}$ accounts for the washout induced by $\Delta L=2$ scattering processes. The corresponding equilibrium yields are

\begin{equation}
Y_{\Sigma}^{\rm eq}
=
\frac{135g_{\Sigma}}
{16\pi^4g_*}
z^2K_2(z),
\qquad
Y_l^{\rm eq}
=
\frac{3}{4}
\frac{45\zeta(3)g_l}
{2\pi^4g_*},
\end{equation}

with $g_*=106.75$.

\noindent Successful leptogenesis requires the heavy fermion triplets to decay sufficiently out of thermal equilibrium so that the generated lepton asymmetry is not erased by inverse decays and lepton-number-violating scattering processes. Depending on the value of the decay parameter, leptogenesis proceeds in three distinct regimes: weak washout ($k\ll1$), intermediate washout ($k\sim1$), and strong washout ($k\gg1$)~\cite{Davidson:2008bu,Marciano:2024nwm}. For all the benchmark points considered, the strong washout is always realized, allowing the washout effects to be safely neglected as mentioned in Ref.~\cite{Marciano:2024nwm, Davidson:2002qv, Lu:2019tjj, Kofman:2003nx}  The evolution of the lightest fermion-triplet abundance and the generated \(B-L\) asymmetry in the standard radiation-dominated Universe is shown in Fig. 2 for the three benchmark points BP1, BP2, and BP3. The resulting baryon asymmetry is then compared with the observed baryon asymmetry of the Universe. The left panel displays the evolution of \(Y_{\Sigma_1}\) as a function of \(z=M_{\Sigma_1}/T\), together with its equilibrium abundance \(Y_{\Sigma_1}^{\rm eq}\). At small \(z\), the triplets are relativistic and their abundance closely follows the equilibrium distribution. As the Universe expands and cools, the triplets become non-relativistic and their equilibrium abundance decreases. The departure from equilibrium, followed by the rapid depletion of the triplet population through decays and annihilations, leads to the suppression of \(Y_{\Sigma_1}\) at large \(z\). The close agreement between the abundance curves for the three benchmark points indicates that their overall thermal evolution is similar, despite the differences in their underlying CP-violating parameters.

The right panel of Fig. 2 shows the evolution of the \(B-L\) asymmetry. At early times, the asymmetry remains strongly suppressed because inverse decays and lepton-number-violating scattering processes efficiently erase any asymmetry produced in the plasma. As the temperature decreases, these washout processes gradually become less effective, allowing the CP-violating decays of the lightest fermion triplet to generate a net asymmetry. The asymmetry subsequently approaches a nearly constant value once the relevant production and washout processes become inefficient. The different final magnitudes obtained for BP1, BP2, and BP3 reflect the dependence of the generated asymmetry on the CP-asymmetry parameter and the efficiency with which the produced asymmetry survives washout. The final \(B-L\) yields must be converted into the baryon-to-photon ratio through sphaleron processes before comparison with the observed baryon asymmetry. As evident from Fig. 2, the standard radiation-dominated scenario fails to generate the observed baryon asymmetry for the considered benchmark points. This motivates the consideration of a non-standard cosmological expansion history, which can modify the efficiency of leptogenesis through changes in the expansion rate and washout processes.

Figure 3 provides further insight into the dynamics of leptogenesis by showing the asymmetry-to-abundance ratio and the decay rate relative to the Hubble expansion rate. In the left panel, \(Y_{\Delta}/Y_{\Sigma_1}\) initially increases as the asymmetry is generated while the abundance of the heavy triplets decreases. The ratio reaches a maximum around the period in which the triplets become non-relativistic and their decays contribute significantly to asymmetry production. At later times, the rapid depletion of the triplet abundance and the suppression of the relevant reaction rates cause the ratio to decrease. The similar behaviour of the three curves indicates that the characteristic evolution of the asymmetry relative to the triplet abundance is largely unchanged across the selected benchmark points.

The right panel of Fig. 3 displays the evolution of the ratio of the triplet decay rate to the Hubble expansion rate. This ratio characterizes the competition between particle decays and cosmological expansion. When the interaction rate is comparable to or larger than the expansion rate, decays and inverse decays can efficiently influence the thermal abundance and the generated asymmetry. As the Universe evolves towards larger \(z\), the decay rate becomes increasingly suppressed by the declining number density of the heavy triplets, and the ratio decreases rapidly. Consequently, the decay and inverse-decay processes eventually become ineffective, allowing the generated asymmetry to survive. Taken together, Figs. 2 and 3 illustrate the standard thermal-leptogenesis picture: the final asymmetry is determined by the interplay between CP-violating triplet decays, the departure from thermal equilibrium, and the efficiency of the washout processes. We solve the coupled Boltzmann equations numerically to determine the evolution of the heavy fermion abundance and the resulting baryon asymmetry in both the standard radiation-dominated and fast-expanding cosmological scenarios.

\begin{table}[]
    \centering
    \begin{tabular}{c c c c}
    \hline \hline
        Benchmark Point & $\chi^2_{min}$& $M_{\Sigma_1}$(GeV) & $\epsilon_{CP}$\\
        \hline
        BP1 & 0.062  & $1.39 \times 10^{13}$ & $7.2 \times 10^{-3}$ \\
        \hline
        BP2 &  14.99 & $7.05 \times 10^{12}$ & $1.0 \times 10^{-4}$ \\ \hline
        BP3 & 29.99  &  $1.08 \times 10^{13}$ & $2.6 \times 10^{-4}$ \\ \hline \hline
        
    \end{tabular}
    
    \caption{Benchmark points used in the leptogenesis analysis, together with
the corresponding values of $\chi^2_{\min}$, the heavy fermion mass
$M_{\Sigma_1}$, and the CP-asymmetry parameter $\epsilon_{CP}$.}
    \label{tab:Bp}
\end{table}
\begin{figure}
    \centering
    \includegraphics[width=0.48\linewidth]{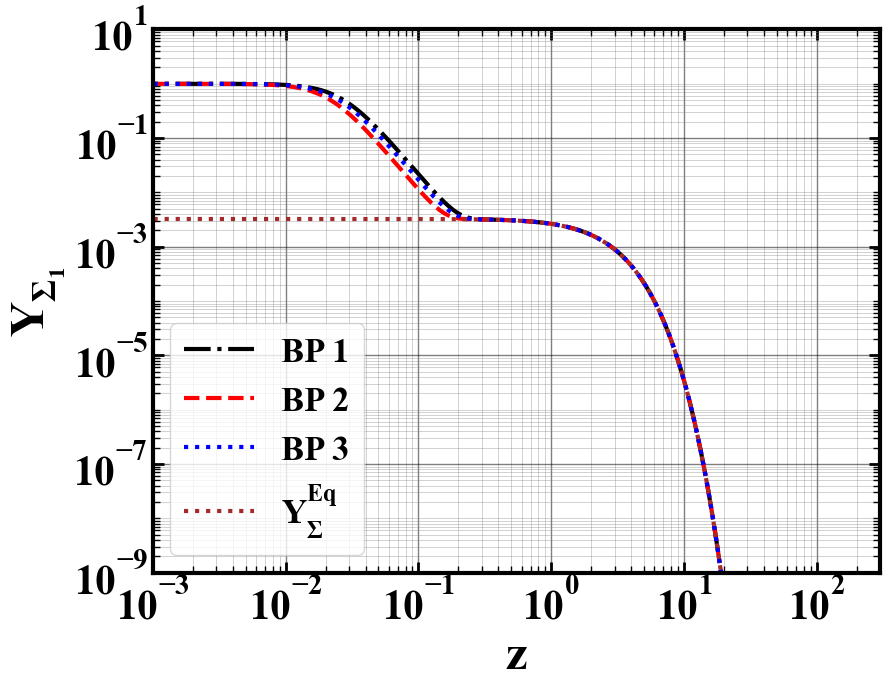}
    \includegraphics[width=0.48\linewidth]{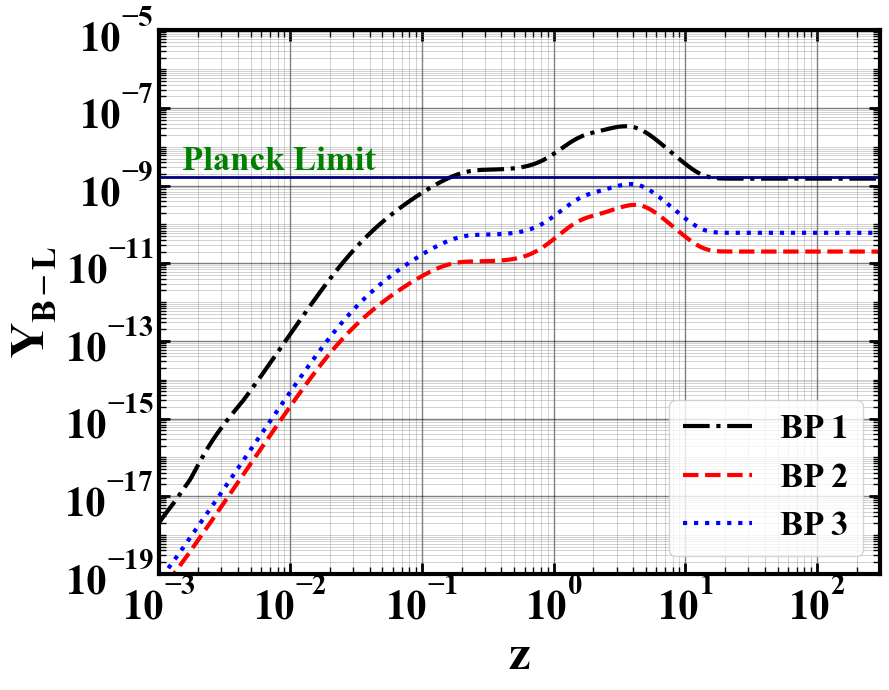}
    \caption{Evolution of the heavy fermion abundance $Y_{\Sigma_1}$ (left)
and the $B-L$ asymmetry $Y_{B-L}$ (right) as a function of
$z=M_{\Sigma_1}/T$ in the standard radiation-dominated cosmology.
The results are shown for the three benchmark points BP1, BP2, and BP3.
The equilibrium abundance $Y_{\Sigma_1}^{\rm Eq}$ is shown in the left
panel, while the horizontal line in the right panel denotes the observed
value of the baryon asymmetry.}
    \label{lepto_1}
\end{figure}
\begin{figure}
    \centering
    \includegraphics[width=0.48\linewidth]{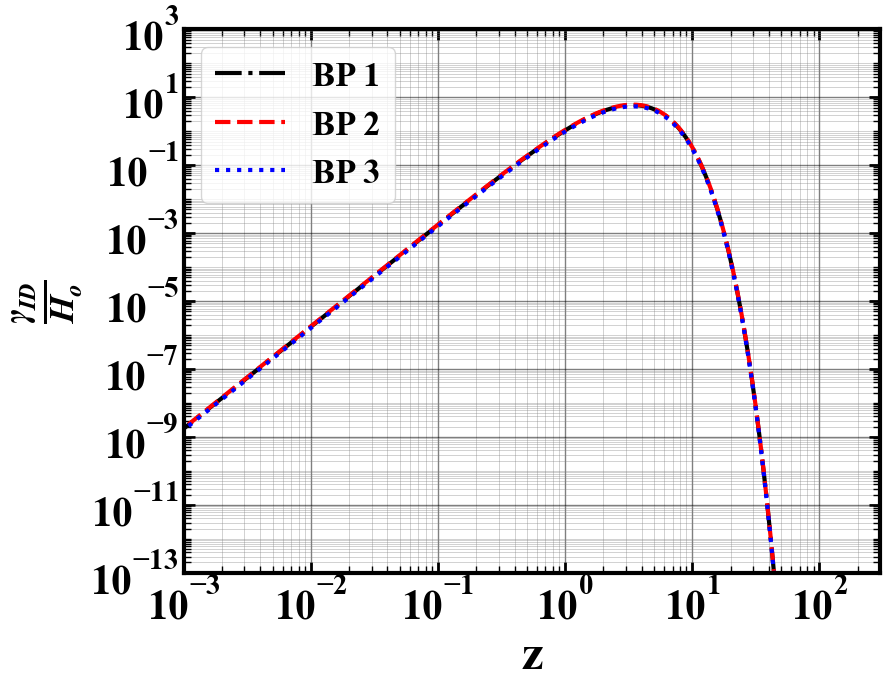}
    \includegraphics[width=0.48\linewidth]{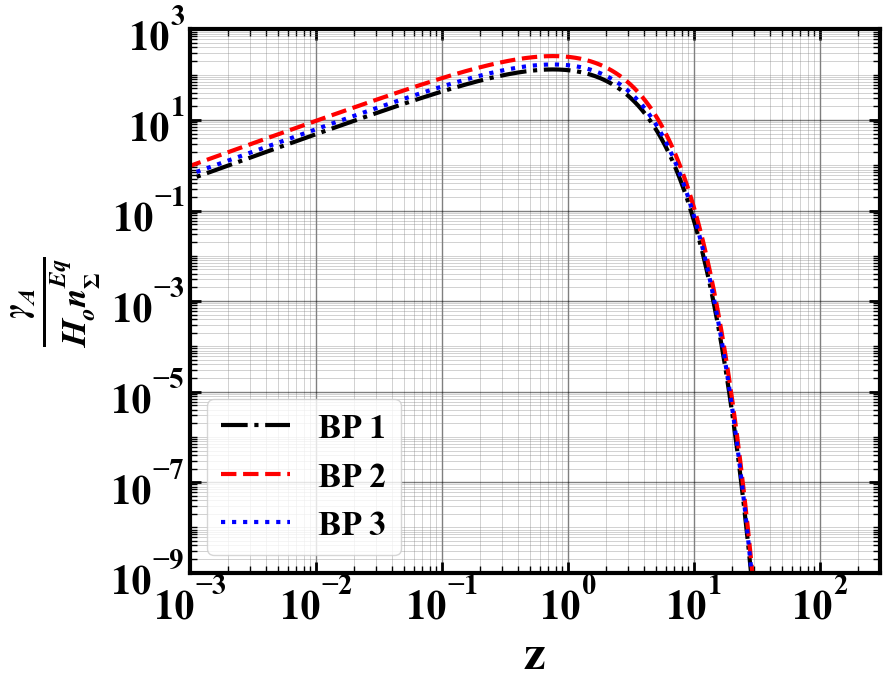}
    \caption{Evolution of the asymmetry-to-abundance ratio $Y_{\Delta}/Y_{\Sigma}$
(left) and the ratio of the decay rate to the Hubble expansion rate
$\Gamma_{\Sigma}/H_{\Sigma}^{\rm Eq}$ (right) as a function of
$z=M_{\Sigma_1}/T$ in the standard radiation-dominated cosmology.
The results are shown for the benchmark points BP1, BP2, and BP3.}
    \label{lepto_2}
\end{figure}

\section{Fast Expanding Universe}

\noindent
In the standard cosmological framework, the evolution of the Universe before the onset of Big Bang Nucleosynthesis (BBN) is assumed to be radiation dominated. The corresponding radiation energy density is given by~\cite{Riotto:2002yw}

\begin{equation}
\rho_{\rm rad}=\frac{\pi^2}{30}\,g_*\,T^4,
\end{equation}

where $g_*$ denotes the effective number of relativistic degrees of freedom. The expansion rate of the Universe is then determined by the Friedmann equation~\cite{Giudice:2000ex}

\begin{equation}
H=\sqrt{\frac{8\pi G\rho_{\rm rad}}{3}}
=1.66\,\sqrt{g_*}\,\frac{T^2}{M_P},
\end{equation}
with $M_P=1.22\times10^{19}\,\mathrm{GeV}$ being the Planck mass. The conventional cosmological picture assumes that the radiation-dominated era begins immediately after reheating. However, this assumption is not unique. Several well-motivated extensions of the Standard Model predict the existence of additional energy components that can dominate the expansion of the Universe before the onset of BBN. Such a non-standard cosmological phase modifies the Hubble expansion rate and can significantly affect thermal processes occurring in the early Universe, including leptogenesis. To illustrate this possibility, we introduce an additional real scalar field $\phi$ whose energy density redshifts faster than radiation. We assume that its energy density scales with the scale factor as~\cite{DEramo:2017gpl}

\begin{equation}
\rho_\phi \propto a^{-(4+n)},
\qquad n>0,
\end{equation}

where the parameter $n$ determines the rate at which the scalar energy density decreases.Comparing this scaling relation with the standard evolution of a cosmological component, \(\rho_\phi\propto a^{-3(1+w_\phi)}\), we obtain \(w_\phi=(1+n)/3\). Thus, the two benchmark scenarios considered in this work correspond to \(w_\phi=2/3\) for \(n=1\) and \(w_\phi=1\) for \(n=2\). We adopt this scaling as a phenomenological description of the additional cosmological component without specifying its underlying microscopic realization. For $n>0$, the scalar component dilutes more rapidly than radiation and therefore dominates the expansion only during an early epoch before radiation eventually becomes the dominant component. In the present framework, the scalar field \(\phi\) is introduced solely as an additional cosmological component responsible for modifying the expansion history of the early Universe.  We assume that \(\phi\) is decoupled from the SM thermal plasma and interacts with it only gravitationally. Consequently, its energy density evolves independently of the radiation bath, with no appreciable entropy transfer to the SM sector. This assumption allows us to treat the comoving entropy of the thermal plasma as conserved throughout the cosmological evolution considered here. The entropy density of the thermal plasma is

\begin{equation}
s=\frac{2\pi^2}{45}\,g_{*s}\,T^3,
\end{equation}

where $g_{*s}$ denotes the effective number of relativistic degrees of freedom associated with the entropy density. Throughout this work, we assume that the entropy in a comoving volume is conserved,

\begin{equation}
S=sa^3,
\end{equation}

which implies that the quantity \(g_{*s}T^3a^3\) remains constant during the cosmological evolution considered in this work. This follows from our assumption that the scalar component is decoupled from the SM thermal plasma and does not transfer appreciable entropy to the radiation bath. Consequently, the comoving entropy of the thermal plasma remains conserved during the evolution considered here.
We agree that appreciable energy transfer from the scalar field to the SM thermal bath would modify the cosmological evolution and could invalidate the assumption of entropy conservation. In our revised framework, the scalar field is treated as a decoupled cosmological component, with negligible direct energy transfer to the SM thermal plasma. Consequently, its energy density evolves independently of the radiation bath, and the entropy of the SM thermal plasma remains conserved during the epoch considered in our analysis.
\begin{equation}
\rho_\phi(T_R)=\rho_{\rm rad}(T_R).
\end{equation}

Using the scaling relation in Eq.~(20), the scalar energy density at an arbitrary temperature can be expressed as

\begin{equation}
\rho_\phi(T)
=
\rho_\phi(T_R)
\left[
\frac{g_*(T_R)}{g_*(T)}
\left(
\frac{g_{*s}(T)}
{g_{*s}(T_R)}
\right)^{\frac{4+n}{3}}
\left(
\frac{T}{T_R}
\right)^n
\right].
\end{equation}

The total energy density of the Universe is therefore

\begin{equation}
\rho_{\rm tot}
=
\rho_{\rm rad}
+
\rho_\phi
=
\rho_{\rm rad}
\left[
1+
\frac{g_*(T_R)}{g_*(T)}
\left(
\frac{g_{*s}(T)}
{g_{*s}(T_R)}
\right)^{\frac{4+n}{3}}
\left(
\frac{T}{T_R}
\right)^n
\right].
\end{equation}

For simplicity, we assume that both $g_*$ and $g_{*s}$ remain approximately constant over the temperature range relevant for leptogenesis. Under this approximation, the above expression reduces to

\begin{equation}
\rho_{\rm tot}
=
\rho_{\rm rad}
\left[
1+
\left(
\frac{T}{T_R}
\right)^n
\right].
\end{equation}

The corresponding Hubble expansion rate becomes

\begin{equation}
H'
=
1.66\,\sqrt{g_*}\,
\frac{T^2}{M_P}
\left[
1+
\left(
\frac{T}{T_R}
\right)^n
\right]^{1/2}
=
H
\left[
1+
\left(
\frac{T}{T_R}
\right)^n
\right]^{1/2},
\end{equation}

where $H$ denotes the Hubble parameter in the standard radiation-dominated Universe.

It follows that, for temperatures well above the transition temperature ($T\gg T_R$), the expansion rate is enhanced relative to the standard cosmology. Consequently, the Universe undergoes a phase of fast expansion before radiation domination is established. Since the interaction rates of thermal processes compete with the Hubble expansion rate, this modified cosmological background can substantially influence the efficiency of particle interactions, freeze-out dynamics, and the generation of the baryon asymmetry.

The transition temperature is constrained by the successful predictions of BBN. For a given value of $n$, the BBN bound requires

\begin{equation}
T_R\geq (15.4)^{1/n}\ {\rm MeV}.
\end{equation}

Since our primary interest is the effect of the fast-expanding phase on thermal leptogenesis, we consider transition temperatures well above the BBN scale. This ensures that the modified expansion history influences the leptogenesis epoch while leaving the successful predictions of BBN unchanged.
\section{Leptogenesis in a Fast Expanding Universe}

\noindent
In the standard radiation-dominated Universe, the evolution of the heavy fermion triplets is governed by the competition between their interaction rates and the Hubble expansion rate. Successful thermal leptogenesis requires the decay of the heavy fermions to occur sufficiently out of thermal equilibrium so that the generated lepton asymmetry is not erased by inverse decays and lepton-number-violating scattering processes. In the fast-expanding cosmological scenario discussed in the previous section, the enhanced expansion rate modifies this competition and consequently affects the efficiency of leptogenesis.

As discussed earlier, the additional scalar field contributes to the total energy density of the Universe before the onset of radiation domination, leading to a modified Hubble expansion rate,

\begin{equation}
H(T)
=
H_R(T)
\left[
1+
\left(
\frac{T}{T_R}
\right)^n
\right]^{1/2},
\qquad
T\geq T_R,
\end{equation}

where $H_R(T)$ denotes the Hubble parameter in the standard radiation-dominated Universe. For temperatures below the transition temperature $T_R$, the scalar energy density rapidly becomes negligible, and the standard cosmological evolution is recovered.

The enhanced expansion rate modifies the competition between the interaction rates and cosmic expansion, affecting the departure of the heavy fermion triplets from equilibrium and the efficiency of the associated washout processes. The resulting impact on leptogenesis depends on the interplay between decays, inverse decays, and gauge-mediated annihilations.

It is important to emphasize that the CP asymmetry generated in the decay of the heavy fermion triplets is entirely determined by the underlying particle physics of the model and therefore remains unchanged. The modification arises solely from the cosmological background through the enhanced expansion rate, which alters the thermal evolution of the heavy fermion triplets and the efficiency of the washout processes. Consequently, even for identical particle-physics parameters, the final baryon asymmetry can differ significantly from that obtained in the standard radiation-dominated Universe.

To quantify these effects, we replace the standard Hubble parameter in the Boltzmann equations by the modified expansion rate given above and numerically solve the coupled equations governing the evolution of the fermion-triplet abundance and the $B-L$ asymmetry. We then compare the resulting baryon asymmetry with that obtained in the standard cosmological scenario for different values of the fast-expansion parameter $n$, thereby illustrating the impact of the modified expansion history on the efficiency of thermal leptogenesis.
\section{Results for $n=1$}

\begin{figure}
    \centering
    \includegraphics[width=0.48\linewidth]{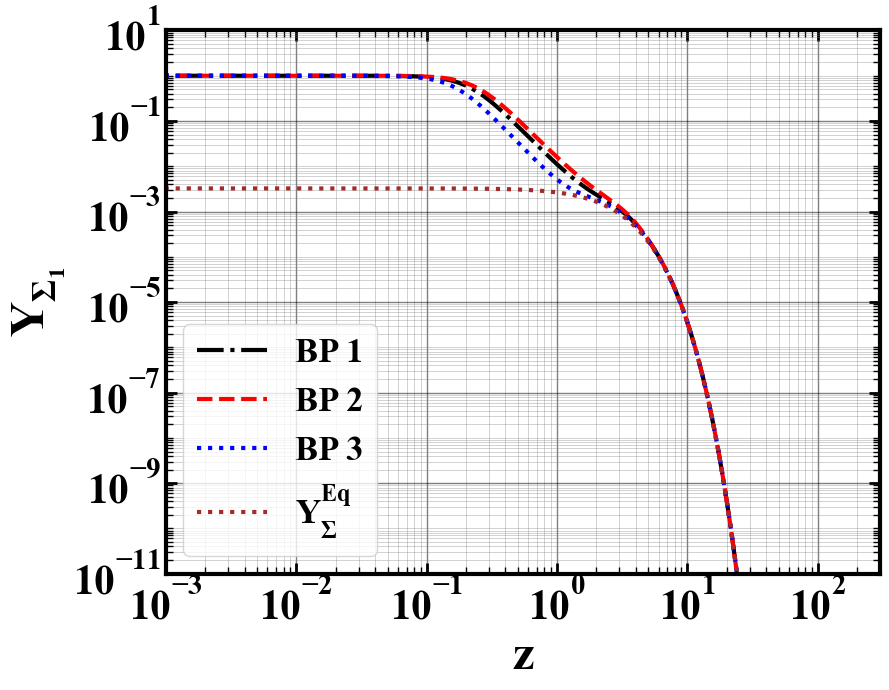}
    \includegraphics[width=0.48\linewidth]{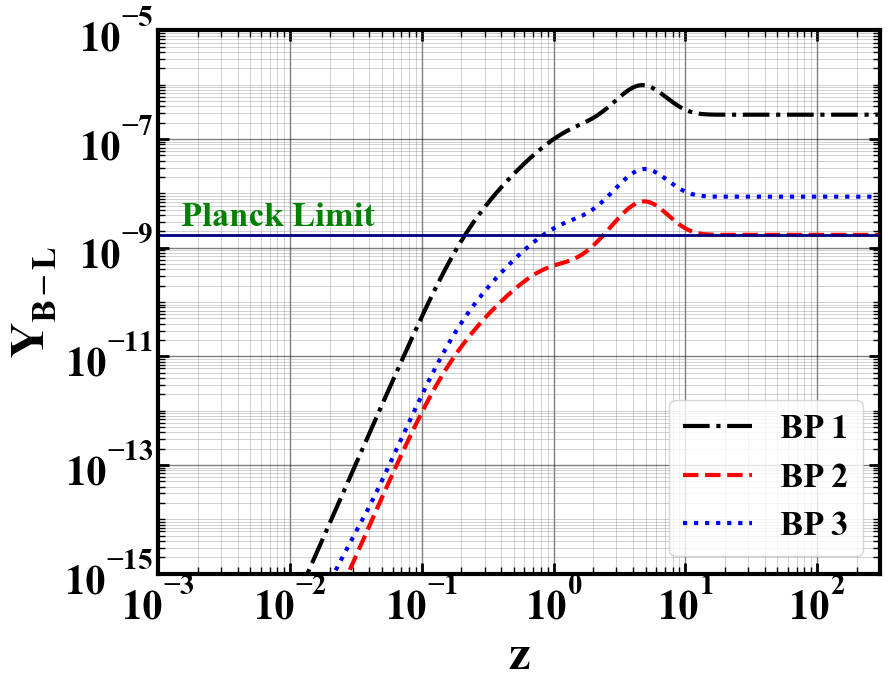}
    \caption{Evolution of the heavy fermion abundance $Y_{\Sigma_1}$ (left)
and the $B-L$ asymmetry $Y_{B-L}$ (right) as a function of
$z=M_{\Sigma_1}/T$ for the fast-expanding cosmology with $n=1$.
The results are shown for the three benchmark points BP1, BP2, and BP3.
The equilibrium abundance $Y_{\Sigma_1}^{\rm Eq}$ is shown by the
dotted black curve in the left panel, while the horizontal line in
the right panel indicates the observed value of the baryon asymmetry.}
    \label{lepto_3}
\end{figure}

\begin{figure}
    \centering
    \includegraphics[width=0.48\linewidth]{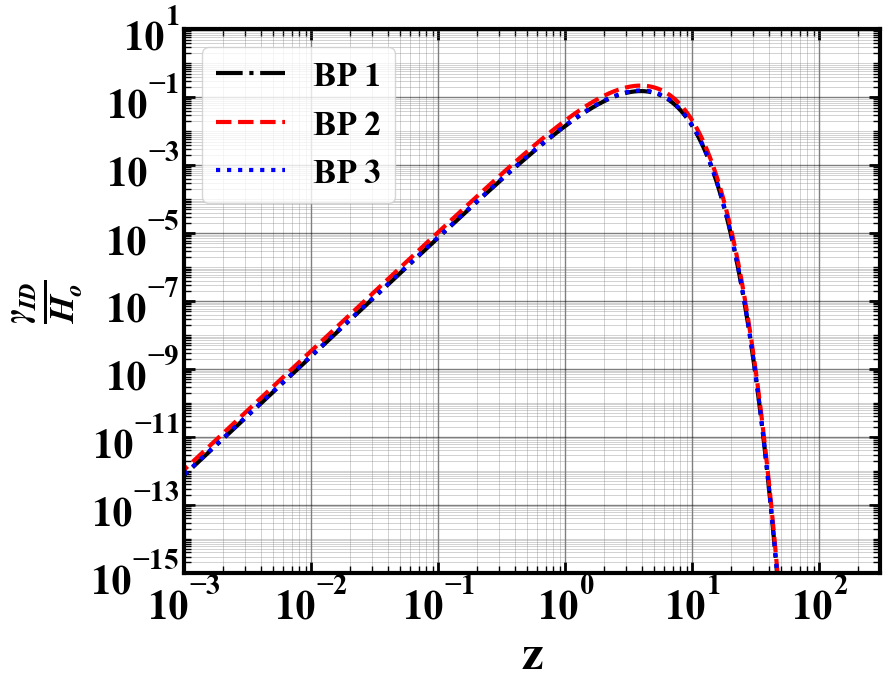}
    \includegraphics[width=0.48\linewidth]{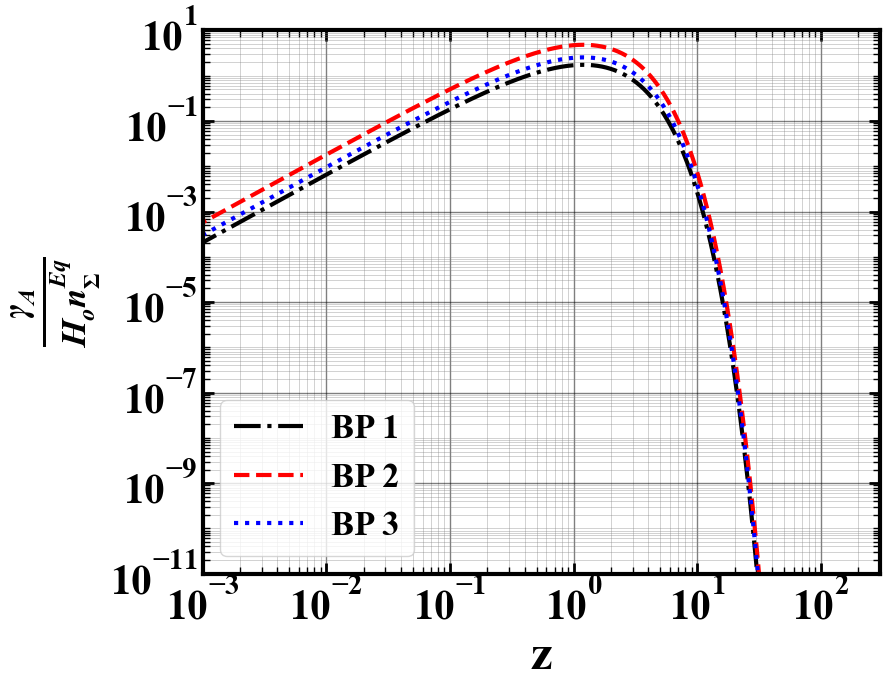}
    \caption{Evolution of the asymmetry-to-entropy ratio and the ratio of
the decay rate to the Hubble expansion rate as a function of
$z=M_{\Sigma_1}/T$ for the fast-expanding cosmology with $n=1$.
The results are shown for the benchmark points BP1, BP2, and BP3.}
    \label{lepto_4}
\end{figure}

\noindent
The evolution of the lightest fermion-triplet abundance, the generated $B-L$ asymmetry, and the corresponding decay and annihilation reaction densities for the fast-expanding Universe with $n=1$ are shown in Fig.~\ref{lepto_3} and ~\ref{lepto_4}. Although the three benchmark points exhibit nearly identical thermal evolution, they differ in the magnitude of the generated asymmetry due to their distinct CP-violating parameters.

The upper-left panel illustrates the evolution of the normalized abundance $Y_{\Sigma_1}$ as a function of $z=M_{\Sigma_1}/T$. At early times ($z\ll1$), the heavy fermion triplets remain in thermal equilibrium with the plasma, and their abundance closely follows the equilibrium distribution. As the temperature decreases, the interaction rates become insufficient to maintain equilibrium, causing the triplets to decouple from the thermal bath. Their abundance subsequently decreases rapidly through out-of-equilibrium decays and becomes exponentially suppressed at large values of $z$. The nearly overlapping curves indicate that the production and freeze-out of the heavy triplets are largely insensitive to the benchmark choice.

The upper-right panel shows the evolution of the generated $B-L$ asymmetry. At early times, inverse decays and lepton-number-violating scattering processes efficiently erase any asymmetry that is produced. Once these washout processes become ineffective, the out-of-equilibrium decays of the lightest fermion triplet generate a net lepton asymmetry, which gradually approaches a constant value. Among the benchmark points, BP3 yields the largest final asymmetry, followed by BP1 and BP2. After sphaleron conversion, the predicted baryon asymmetry in all three cases is consistent with the observed value reported by the Planck collaboration.

The lower-left panel presents the normalized decay reaction density, $\gamma_D/(n_\gamma H_{\rm eff})$. As the heavy fermion triplets become non-relativistic, the decay reaction density increases and reaches its maximum around $z\sim\mathcal{O}(1)$. At later times, it decreases rapidly because of the Boltzmann suppression of the heavy-particle abundance. The nearly identical behaviour observed for all benchmark points indicates that the decay dynamics are only weakly affected by the underlying model parameters.

The lower-right panel displays the normalized annihilation reaction density, $\gamma_A/(n_\gamma H_{\rm eff})$. Annihilation processes are highly efficient at early times, maintaining thermal equilibrium and contributing to the washout of the generated asymmetry. As the Universe expands and cools, the annihilation rate decreases rapidly owing to the depletion of the heavy fermion triplets. This suppression significantly reduces the washout efficiency, allowing the generated lepton asymmetry to survive. The onset of this rapid decline coincides with the saturation of the $B-L$ asymmetry, indicating that the final asymmetry is established once the washout processes become ineffective.

Overall, the results demonstrate that a fast-expanding cosmological background with $n=1$ provides favorable conditions for thermal leptogenesis. The enhanced expansion rate suppresses the efficiency of washout processes while preserving the out-of-equilibrium decay of the heavy fermion triplets, leading to successful generation of the observed baryon asymmetry. Although the thermal evolution remains similar for all benchmark points, the final asymmetry is determined primarily by the corresponding CP asymmetry.

\section{Results for $n=2$}

\begin{figure}
    \centering
    \includegraphics[width=0.48\linewidth]{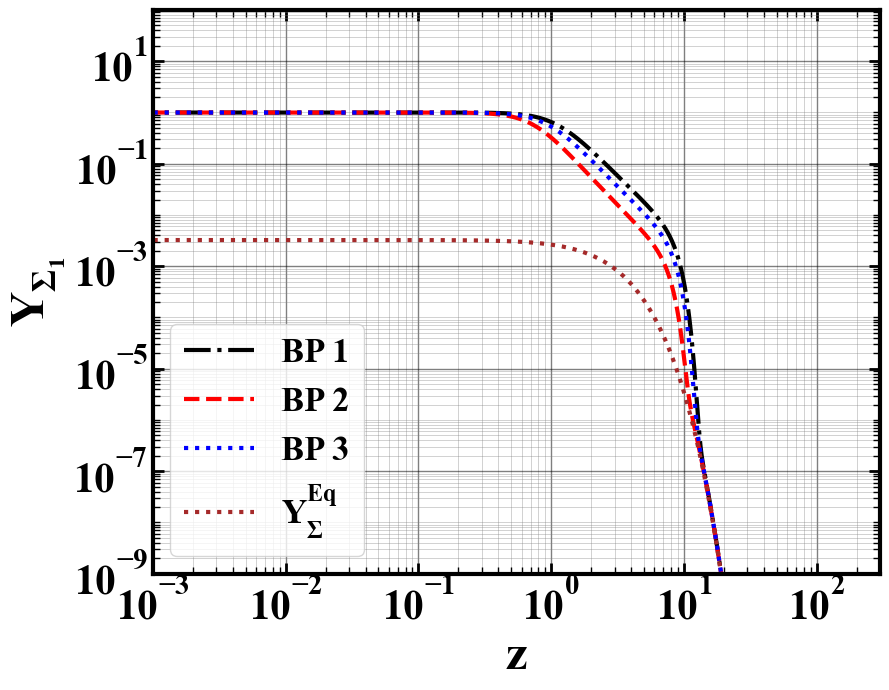}
    \includegraphics[width=0.48\linewidth]{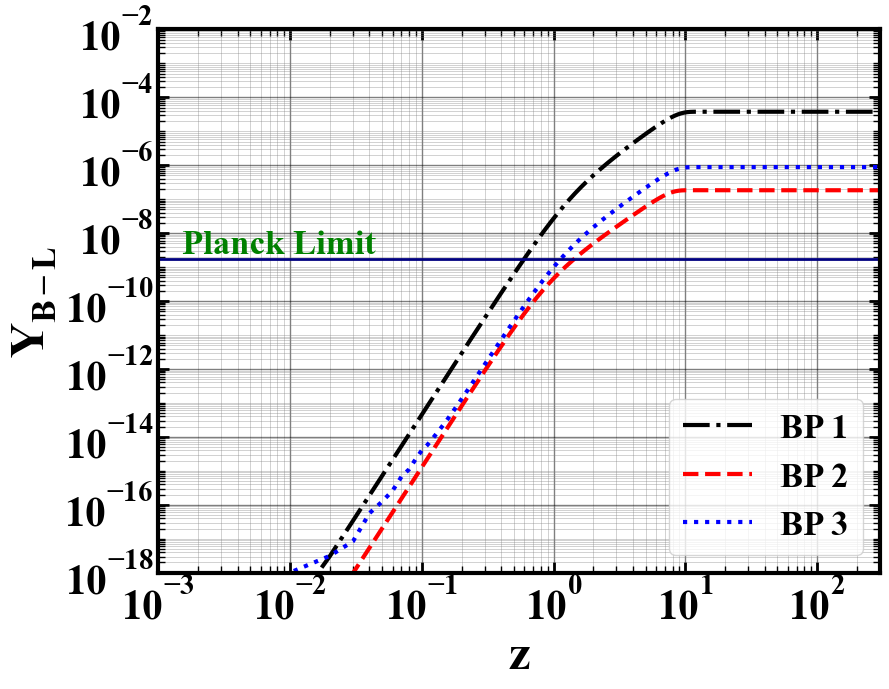}
    \caption{Evolution of the heavy fermion abundance $Y_{\Sigma_1}$ (left)
and the $B-L$ asymmetry $Y_{B-L}$ (right) as a function of
$z=M_{\Sigma_1}/T$ for the fast-expanding cosmology with $n=2$.
The results are shown for the three benchmark points BP1, BP2, and BP3.
The equilibrium abundance $Y_{\Sigma_1}^{\rm Eq}$ is shown by the
dotted black curve in the left panel, while the horizontal line in
the right panel indicates the observed value of the baryon asymmetry.}
    \label{lepto_5}
\end{figure}

\begin{figure}
    \centering
    \includegraphics[width=0.48\linewidth]{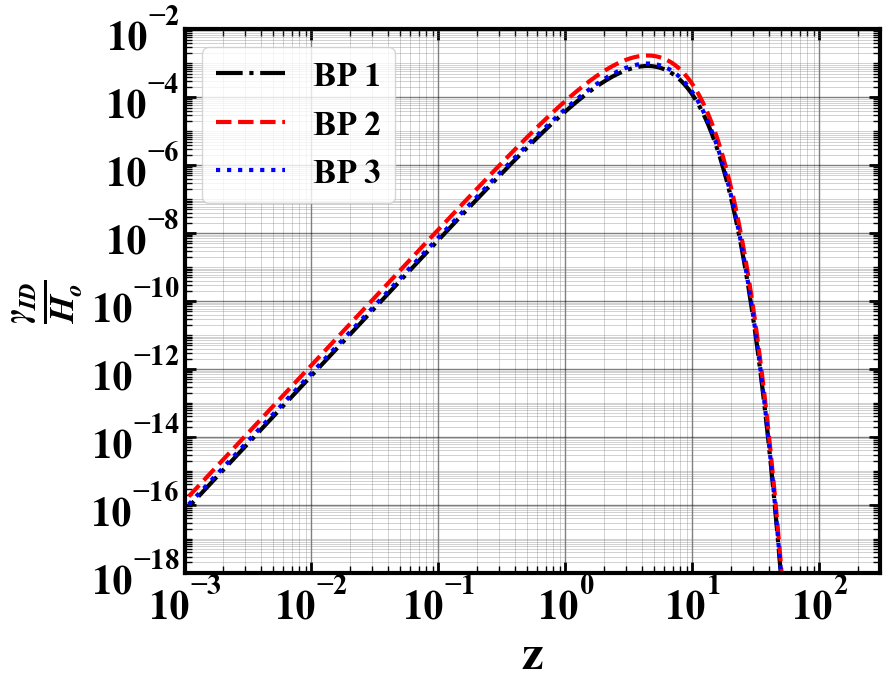}
    \includegraphics[width=0.48\linewidth]{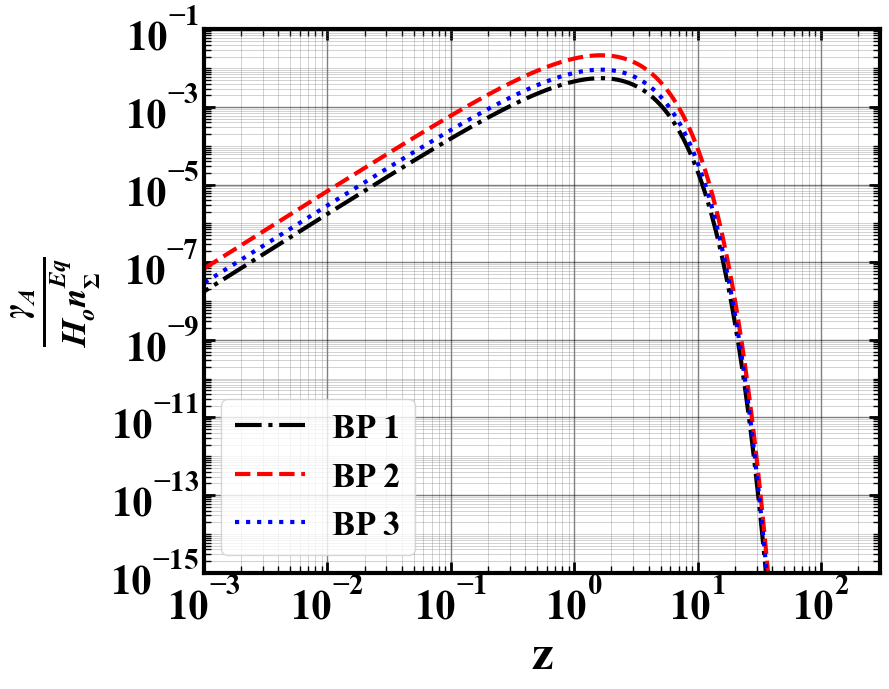}
    \caption{Evolution of the asymmetry-to-entropy ratio and the ratio of
the decay rate to the Hubble expansion rate as a function of
$z=M_{\Sigma_1}/T$ for the fast-expanding cosmology with $n=2$.
The results are shown for the benchmark points BP1, BP2, and BP3.}
    \label{lepto_6}
\end{figure}

\noindent
The evolution of the lightest fermion-triplet abundance, the generated $B-L$ asymmetry, and the corresponding decay and annihilation reaction densities for the fast-expanding Universe with $n=2$ are presented in Fig.~\ref{lepto_5} and ~\ref{lepto_6}. While the overall thermal evolution remains similar to that observed for $n=1$, the larger expansion rate further suppresses the washout processes, leading to noticeable differences in the final baryon asymmetry.

The upper-left panel shows the evolution of the normalized abundance $Y_{\Sigma_1}$ as a function of $z=M_{\Sigma_1}/T$. At high temperatures ($z\ll1$), the heavy fermion triplets remain in thermal equilibrium with the plasma and closely follow their equilibrium abundance. As the temperature decreases, the interaction rates become smaller than the Hubble expansion rate, causing the triplets to depart from equilibrium. Their abundance subsequently decreases through out-of-equilibrium decays and becomes exponentially suppressed at large values of $z$. The nearly overlapping curves indicate that the production and freeze-out of the heavy fermion triplets are only weakly dependent on the benchmark parameters.

The upper-right panel illustrates the evolution of the generated $B-L$ asymmetry. During the early stages of the evolution, inverse decays and lepton-number-violating scattering processes efficiently wash out the generated asymmetry. As these processes become ineffective, the out-of-equilibrium decays of the lightest fermion triplet generate a net lepton asymmetry, which gradually approaches a constant value. Among the benchmark points, BP3 produces the largest final asymmetry, whereas BP2 yields the smallest. After sphaleron conversion, the resulting baryon asymmetry for all benchmark points is consistent with the observed value reported by the Planck collaboration.

The lower-left panel presents the normalized decay reaction density, $\gamma_D/(n_\gamma H_{\rm eff})$. As the heavy fermion triplets become non-relativistic, the decay reaction density increases and reaches its maximum around $z\sim\mathcal{O}(1)$. At later times, it decreases rapidly due to the Boltzmann suppression of the heavy-particle abundance. Although small differences in the peak values are visible among the benchmark points, the overall decay dynamics remain essentially unchanged.

The lower-right panel displays the normalized annihilation reaction density, $\gamma_A/(n_\gamma H_{\rm eff})$. At early times, annihilation processes efficiently maintain thermal equilibrium and contribute to the washout of the generated asymmetry. As the Universe expands and cools, the annihilation reaction density decreases rapidly, leading to a substantial reduction in the washout efficiency. This suppression allows the generated lepton asymmetry to survive and eventually freeze to its final value. The sharp decrease in the annihilation rate coincides with the saturation of the $B-L$ asymmetry, confirming that the final asymmetry is established once the washout processes become ineffective.

Overall, the results show that the fast-expanding cosmological background with $n=2$ provides even more favorable conditions for thermal leptogenesis than the $n=1$ case. The larger expansion rate further suppresses the washout processes, thereby enhancing the survival of the generated lepton asymmetry. Although the thermal evolution of the heavy fermion triplets remains largely unchanged, the final baryon asymmetry is primarily determined by the interplay between the CP asymmetry and the reduced washout efficiency.


\section{Comparison of leptogenesis in the standard and fast-expanding cosmologies}

A comparison of Figs. 2–7 highlights the effect of the modified expansion history on the generation and subsequent evolution of the \(B-L\) asymmetry. In the standard radiation-dominated scenario, the Hubble expansion rate is determined entirely by the radiation energy density. In the presence of the additional scalar component considered here, the expansion rate is modified to
\[
H(T)=H_{\rm R}(T)\left[1+
\left(\frac{T}{T_{\rm R}}\right)^n\right]^{1/2},
\]
where \(H_{\rm R}\) denotes the Hubble rate in the standard radiation-dominated Universe and \(T_{\rm R}\) is the transition temperature. For \(T\gg T_{\rm R}\), the expansion rate is enhanced relative to the standard case, with the enhancement becoming more pronounced as \(n\) increases from 1 to 2. This modification changes the relative importance of decays, inverse decays, and gauge-mediated annihilations during the leptogenesis epoch, thereby affecting both the departure of the fermion triplets from equilibrium and the efficiency of asymmetry production.

In the standard cosmology, shown in Fig. 2, the abundance of the lightest fermion triplet initially follows its equilibrium distribution. As the temperature decreases, the equilibrium abundance becomes Boltzmann suppressed and the triplets eventually depart from equilibrium. The corresponding evolution in the fast-expanding scenarios, displayed in Figs. 4 and 6, retains the same overall behaviour. However, the departure from equilibrium and the subsequent depletion of the triplet abundance occur under a different balance between the interaction rates and the Hubble expansion rate. The differences are more apparent for \(n=2\), for which the expansion rate is more strongly enhanced at temperatures above \(T_{\rm R}\). Nevertheless, the close similarity between the benchmark curves within each cosmological scenario indicates that the overall abundance evolution is not strongly differentiated by the benchmark choice.

The evolution of the \(B-L\) asymmetry exhibits a more pronounced dependence on the cosmological background. In the standard radiation-dominated case, the asymmetry develops gradually as the CP-violating decays of the lightest triplet become effective. At the same time, inverse decays and lepton-number-violating scattering processes tend to erase the generated asymmetry. The final value is therefore determined by the competition between asymmetry production and washout. When the expansion rate is enhanced, the interaction rates become less effective relative to cosmic expansion. In particular, inverse decays and scattering processes have less time to maintain chemical equilibrium and erase the asymmetry. Consequently, a larger fraction of the asymmetry generated during the evolution can survive.

This effect is visible in the comparison of the right panels of Figs. 2, 4, and 6. For the same benchmark point, the final \(B-L\) asymmetry increases as the cosmological background changes from standard radiation domination to \(n=1\) and then to \(n=2\). The enhancement is consistent with the stronger departure from equilibrium and the reduced effectiveness of washout in the faster-expanding scenarios. The difference between the benchmark points, meanwhile, reflects their distinct CP-asymmetry parameters. Since the particle-physics parameters are held fixed when comparing the cosmological scenarios, the change in the final asymmetry is attributable to the modified expansion history rather than to an increase in the intrinsic CP asymmetry.

The reaction-density plots provide further insight into this behaviour. In Figs. 3, 5, and 7, the decay reaction density is normalized to the equilibrium photon density and the effective Hubble rate, while the gauge-annihilation reaction density is normalized to the corresponding equilibrium density and expansion rate. These normalized quantities measure the effectiveness of the respective processes relative to cosmic expansion. Their evolution therefore provides a useful indication of when the interactions can maintain equilibrium and when they become inefficient.

The normalized decay reaction density increases as the triplets become non-relativistic and their decays become increasingly important relative to the thermal evolution. It subsequently falls rapidly as the heavy-particle population becomes Boltzmann suppressed. In the fast-expanding scenarios, the enhanced Hubble rate reduces the normalized decay reaction density relative to its standard-cosmology value. The effect is more pronounced for \(n=2\) than for \(n=1\), particularly during the epoch in which the scalar component contributes appreciably to the total energy density. This does not imply that the microscopic decay width has changed: the decay width is fixed by the underlying particle-physics parameters, whereas its importance relative to the cosmological expansion is reduced.

A similar distinction is important for interpreting the gauge-annihilation reaction density. The fermion triplets carry electroweak gauge charges and therefore undergo gauge-mediated annihilations, which can maintain their abundance close to equilibrium even when the Yukawa-mediated decays are becoming inefficient. These annihilations do not themselves generate the CP asymmetry; instead, they influence the abundance of triplets available to decay and hence affect the efficiency of leptogenesis. As shown by the right panels of Figs. 3, 5, and 7, the normalized annihilation reaction density decreases as the expansion rate is enhanced. The reduction is more pronounced for \(n=2\), reflecting the larger value of \(H(T)\) at a given temperature in the fast-expanding regime. Thus, gauge annihilations become less effective relative to expansion, allowing the triplet population to depart more readily from its equilibrium evolution.

The behaviour of the decay and annihilation reaction densities should be considered together. A larger expansion rate reduces the normalized effectiveness of both processes, but the resulting asymmetry depends on their relative importance and on the timing of their departure from equilibrium. In particular, reducing the effectiveness of inverse decays and lepton-number-violating scatterings favours the survival of the generated \(B-L\) asymmetry. The suppression of gauge annihilations also modifies the evolution of the triplet abundance and can alter the temperature interval over which out-of-equilibrium decays contribute significantly. The final enhancement of the asymmetry therefore results from the combined effect of the modified triplet dynamics and the reduced efficiency of washout, rather than from the suppression of any single reaction alone.

The ratio of the decay rate to the Hubble expansion rate provides a complementary measure of the departure from equilibrium. In the standard cosmology, this ratio reflects the competition between triplet decays and radiation-driven expansion. In the \(n=1\) and \(n=2\) cases, the enhanced expansion rate lowers the relative importance of the decay process during the scalar-dominated epoch. The suppression is stronger for \(n=2\), as can be seen from the corresponding panels in Figs. 3, 5, and 7. As the temperature decreases below the transition scale, the scalar contribution becomes negligible and the standard cosmological evolution is recovered. The resulting changes in the decay-to-expansion ratio, together with the reduced effectiveness of the washout processes, explain why the final asymmetry differs among the three cosmological scenarios.

Overall, the comparison demonstrates that the expansion history of the early Universe can significantly modify the efficiency of Type-III thermal leptogenesis without changing the underlying CP-violating parameters. The standard radiation-dominated scenario provides the reference evolution, whereas the \(n=1\) and \(n=2\) cases exhibit progressively stronger modifications to the interaction-to-expansion ratios. In the numerical results presented here, this is accompanied by an increase in the final \(B-L\) asymmetry as \(n\) increases. The effect is more pronounced for \(n=2\), where the enhanced expansion rate more strongly suppresses the relative effectiveness of the relevant interaction processes. The results therefore illustrate the importance of treating leptogenesis and the cosmological expansion history consistently when assessing whether a given particle-physics model can account for the observed baryon asymmetry.

\section{Conclusions}

In this work, we have investigated thermal leptogenesis in a Type-III seesaw framework within the context of a fast expanding Universe. The modified cosmological background alters the expansion history of the Universe, thereby affecting the out-of-equilibrium dynamics of the heavy fermion triplets responsible for generating the lepton asymmetry. We have performed a comprehensive numerical analysis for two representative values of the fast expansion parameter, namely $n=1$ and $n=2$, and examined their impact on the evolution of the heavy triplet abundance, the generated $B-L$ asymmetry, and the corresponding decay and washout reaction densities.

Prior to the leptogenesis analysis, we carried out a detailed study of neutrino phenomenology. The model successfully reproduces the current neutrino oscillation data, yielding a minimum chi-square value of $\chi^2_{\rm min}=0.062$. Furthermore, the allowed parameter space predicts the atmospheric mixing angle $\theta_{23}$ to lie in the first octant, while remaining consistent with the latest global neutrino oscillation data.

The Boltzmann evolution demonstrates that the heavy fermion triplets remain in thermal equilibrium at early times and subsequently decay out of equilibrium as the temperature decreases. The generated lepton asymmetry survives once the washout processes become inefficient, eventually freezing to a constant value. For both $n=1$ and $n=2$, all benchmark points successfully produce the observed baryon asymmetry after sphaleron conversion. Although the overall evolution is qualitatively similar for the two cosmological scenarios, the modified expansion history influences the decay and washout reaction rates, leading to different freeze-out dynamics and final asymmetry values.

Overall, our results show that the considered Type-III seesaw framework remains compatible with current neutrino oscillation data while simultaneously providing a successful explanation of the observed baryon asymmetry within a fast expanding cosmological background. The interplay between neutrino phenomenology and the modified early-Universe expansion offers an interesting and viable framework for understanding the origin of neutrino masses and the matter--antimatter asymmetry of the Universe.

\section*{Acknowledgments} 
\noindent The authors would like to thank Amit Dutta Banik for his useful comments and suggestions on the manuscript. Priya and B. C. Chauhan acknowledge the IUCAA for providing the HPC facilities used in this work.

\bibliographystyle{unsrt}
\bibliography{reference.bib} 
\end{document}